# Evidence-Driven Active Diagnosis and Trustworthy Causal Experience Reuse for Failure Recovery in CFD Agents

Yutong Li[1], Yong Yu[1*], Jianqiao Yu[1]

[1]School of Aerospace Engineering, Beijing Institute of Technology, Beijing 100081, China

## Abstract

CFD agents can detect solver failures and incorrect results, but it is not always obvious what change to make when similar symptoms have different causes. Repeated trial and error is inefficient. Reusing repairs without checking their causal basis can propagate unnecessary changes and incorrect diagnoses. We have implemented a plug-in combining Evidence-Driven Active Diagnosis (EAD) and Trustworthy Causal Experience Reuse (TCER) for failure recovery within a finite computational budget. EAD constructs candidate hypotheses, including joint hypotheses formed from root causes with compatible evidence signatures. Their probabilities are updated using observations and intervention outcomes. EAD ranks diagnostic trials and direct repairs using expected information gain and recovery probability, normalized by action cost. TCER stores intervention-supported experience and checks its causal support and applicability before reuse. The plug-in has been incorporated into CFD Forge, which retains responsibility for simulation execution and acceptance checks. The evaluation includes five main cases, seven supplementary cases, and experience-transfer tests involving supersonic forward-facing-step and converging-diverging nozzle flows. EAD corrected all five main cases, compared to three by the original CFD Forge agent. Cumulative CFD runtime was reduced by 53.9%. In the positive-transfer test, TCER reduced interventions from three to one. In the negative-transfer test, TCER prevented reuse of an inapplicable joint-fault explanation and reduced CFD runtime by 49.4% compared to ordinary repair-memory reuse. These results demonstrate that evidence-driven diagnosis and gated causal experience reuse improve recovery success and reduce computational cost.

## 1. Introduction

LLM-based agents are increasingly integrated into computational fluid dynamics (CFD) workflows, but diagnosing failures and selecting effective repairs remain challenging. CFD numerically solves the governing equations of fluid motion to predict flow fields and related quantities. Its predictions support research and engineering design in aerospace, energy, and environmental applications, where accuracy directly affects scientific and engineering decisions. Reliable solutions require appropriate models, meshes, boundary conditions, and numerical methods. Poor choices can cause solver failure or yield incorrect results despite normal completion. Configuring cases and correcting errors therefore requires substantial expertise and manual effort [1]. As agents automate these tasks, they must also decide how to diagnose and repair failures within a finite computational budget. Similar symptoms can arise from different causes, and diagnostic and repair actions incur different costs.

*Corresponding author: yuyong@bit.edu.cn

Current CFD agents address this requirement only in part. General agent mechanisms provide the underlying capabilities: ReAct interleaves reasoning with environment interaction [2], and CRITIC uses external tools to verify and correct model outputs [3]. CFD-specific systems build on these ideas in different ways. MetaOpenFOAM and its successor combine tutorial retrieval, agent collaboration, task decomposition, and iterative verification [4,5]. OpenFOAMGPT and OpenFOAMGPT 2.0 use retrieval and correction loops to coordinate simulation workflows [6,7], while fine-tuning on NL2FOAM improves configuration generation from natural-language requests [8]. ChatCFD incorporates structured knowledge, error localization, and reflection [9]; Foam-Agent uses dependency-aware file generation and execution histories to guide repairs [10]. CFD-copilot combines domain-adapted configuration generation, iterative error correction, and MCP-based post-processing [11]. CFDAgent coordinates preprocessing, immersed-boundary simulation, and post-processing through specialized agents [12]. These systems reduce manual involvement in case construction, execution, and correction through retrieval, verification, and reflection. However, failure recovery also requires a decision mechanism that links competing root-cause explanations to the next action: whether to acquire additional evidence or attempt a repair, and how to balance the expected benefit against CFD cost.

Alongside workflow automation, recent work increasingly addresses the validity of simulation results. PhyNiKCE enforces physical and numerical constraints through symbolic validation [13]. CFD Forge delegates acceptance to deterministic checks [14], AI CFD Scientist inspects flow fields for failures missed by logs [15], and EasyFoam separately evaluates execution, numerical soundness, and quantities of interest [16]. Such checks can establish that a result is unacceptable, but do not necessarily identify its cause or an effective repair. When several explanations remain plausible, agents must still decide what to investigate and when to repair.

Beyond workflow automation, a separate line of work treats diagnosis and discovery as active information gathering. Bayesian experimental design selects interventions by expected information gain, and recent LLM-based systems apply this principle in conversational and symbolic settings. UoT asks follow-up questions chosen by uncertainty-aware rewards [17]; BED-LLM selects queries that maximize expected information gain under a probabilistic model derived from the LLM's predictions [18]; and ACTMED combines Bayesian experimental design with LLM-simulated patient states for clinical test selection [19]. For scientific discovery, LLM-AutoSciLab couples hypothesis generation with hypothesis-conditioned experiment selection and introduces ActiveSciBench, a budget-constrained benchmark [20], while the Model Discovery Agent uses value-of-information experiment design to learn mechanistic models [21]. A-CBO further shows that static learning cannot distinguish near-identical causal structures and instead pairs a frozen LLM with an external Bayesian loop over interventions [22]. We address recovery after solver failure or failed acceptance checks: our plug-in chooses between an informative diagnostic trial and a direct repair, then uses the outcome to update the root-cause diagnosis and guide subsequent recovery.

The first challenge is action selection under causal ambiguity and a finite computational budget. Similar symptoms can require different corrections: divergence may call for a smaller time step, a different reconstruction scheme, or both, while a completed but unacceptable run may need more simulation time or improved initialization. Incorrect diagnoses waste computation, while conservative settings and redundant changes can make successful repairs expensive. An unsuccessful intervention, however, is not necessarily wasted; it can eliminate a competing explanation and change the next decision. Action selection must therefore balance diagnostic information, recovery probability, and computational cost.

The second challenge is turning successful repairs into trustworthy and reusable causal experience. If several settings change before a run succeeds, the outcome alone does not establish which changes were necessary, and reusing the combined repair can propagate redundant edits and incorrect diagnoses. Reflexion retains feedback-informed reflections for subsequent attempts [23], while Voyager builds a library of executable skills verified through task execution [24]. ChatCFD stores reflections [9], while EasyFoam selects experience-derived skill updates through paired validation [16]. These mechanisms support iterative improvement and procedural reuse, but successful execution or improved task performance does not establish which CFD configuration changes were necessary or whether their causal explanation applies to a new failure. Diagnostic experience therefore needs intervention evidence linking causes to outcomes, together with explicit conditions governing its reuse. A separate concern is whether accumulated experience is reused faithfully and whether it generalizes. Zhao et al. find that self-evolving agents often disregard or misinterpret condensed experience [25], and that failure-derived experience repairs previously seen failures but rarely generalizes to unseen tasks, with agents often misinterpreting failures [26]. These findings show that neither faithful use nor transfer of accumulated experience is guaranteed. TCER therefore verifies, before reuse, both the intervention support for a repair's causal explanation and its applicability to the current case, rather than treating any successful repair as reusable knowledge.

We introduce a plug-in that adds evidence-driven active diagnosis and trustworthy causal experience reuse to existing CFD agents. The host agent provides candidate root causes and their expected evidence, executes actions, and applies acceptance checks. The plug-in handles hypothesis construction, probabilistic inference, action scoring, and experience gating. Its Evidence-Driven Active Diagnosis (EAD) module compares expected and observed evidence, constructs compatible joint hypotheses, and computes root-cause probabilities. Drawing on Bayesian experimental design [27], EAD evaluates diagnostic interventions and direct repairs using expected information gain and recovery probability. It ranks actions by dividing the weighted sum of these two quantities by a relative action-cost weight. After each intervention, Bayesian updating revises the root-cause probabilities, and EAD uses the updated scores to select the next action.

The Trustworthy Causal Experience Reuse (TCER) module records configurations, interventions, outcomes, and validated applicability conditions. A trustworthiness gate checks whether intervention evidence supports the recorded causal explanation, while an applicability gate checks whether the current case satisfies its validated conditions. Experience that passes both gates guides recovery; otherwise, EAD continues diagnosis. Together, the two modules enable agents to acquire evidence when it can improve the next decision and reuse supported experience to avoid repeated diagnosis.

The contributions of this paper are:

- An Evidence-Driven Active Diagnosis (EAD) module that treats failure recovery as a diagnostic decision problem, combining joint-hypothesis construction, probabilistic inference, and active selection between diagnostic interventions and direct repairs.

- A Trustworthy Causal Experience Reuse (TCER) mechanism that derives causal experience from intervention histories and controls reuse through separate trustworthiness and applicability gates, so that successful but unsupported repairs are not transferred as causal knowledge.

- Controlled OpenFOAM experiments that evaluate recovery success, computational cost, and diagnostic correctness across solver failures, scientific acceptance failures, and experience-transfer scenarios.

We evaluate these contributions on five main failure cases involving supersonic forward-facing-step and converging–diverging nozzle flows, together with seven supplementary cases and experience-transfer tests. EAD recovers all five main cases, compared with three for the original CFD Forge agent, while reducing total CFD runtime by 53.9%. N02 demonstrates how conservation and theoretical-consistency evidence distinguish an incorrect outlet condition from insufficient runtime. The supplementary cases examine different operating conditions and faults involving initialization, geometry, and interacting causes. In the positive-transfer test, verified experience reduces interventions from three to one. In the negative-transfer test, gated reuse preserves the correct diagnosis and reduces runtime by 49.4% relative to naive repair-memory reuse. These results demonstrate that evidence-driven active diagnosis and selective experience reuse improve recovery success and reduce computational cost.

# 2. Methodology

## 2.1 Plug-in architecture

We develop a plug-in for existing CFD agents with two complementary modules: Evidence-Driven Active Diagnosis (EAD) and Trustworthy Causal Experience Reuse (TCER). EAD selects diagnostic interventions and repairs by combining root-cause inference, information gain, recovery probability, and computational cost. TCER retains intervention-supported causal experience and determines whether it can guide recovery in a subsequent task.

The plug-in is activated when the host agent identifies an unsuccessful simulation, including solver failure and scientific acceptance failure. The host agent provides the simulation configuration, execution evidence, acceptance feedback, and initial root-cause hypotheses. EAD constructs compatible joint hypotheses, estimates root-cause probabilities, and evaluates candidate actions. The selected action is executed through the host agent’s existing tools, and the resulting evidence is returned to the plug-in to update root-cause probabilities and guide further decisions. Recovery success is determined by the host agent’s existing acceptance mechanism.

When relevant experience is available, TCER first checks its evidential support and applicability to the current task. Experience that passes both checks can guide recovery directly. Otherwise, EAD evaluates the available interventions. This interaction allows the plug-in to acquire evidence when needed and reuse validated experience when the current task supports its application. Figure 1 summarizes the plug-in architecture and its interaction with the host CFD agent.

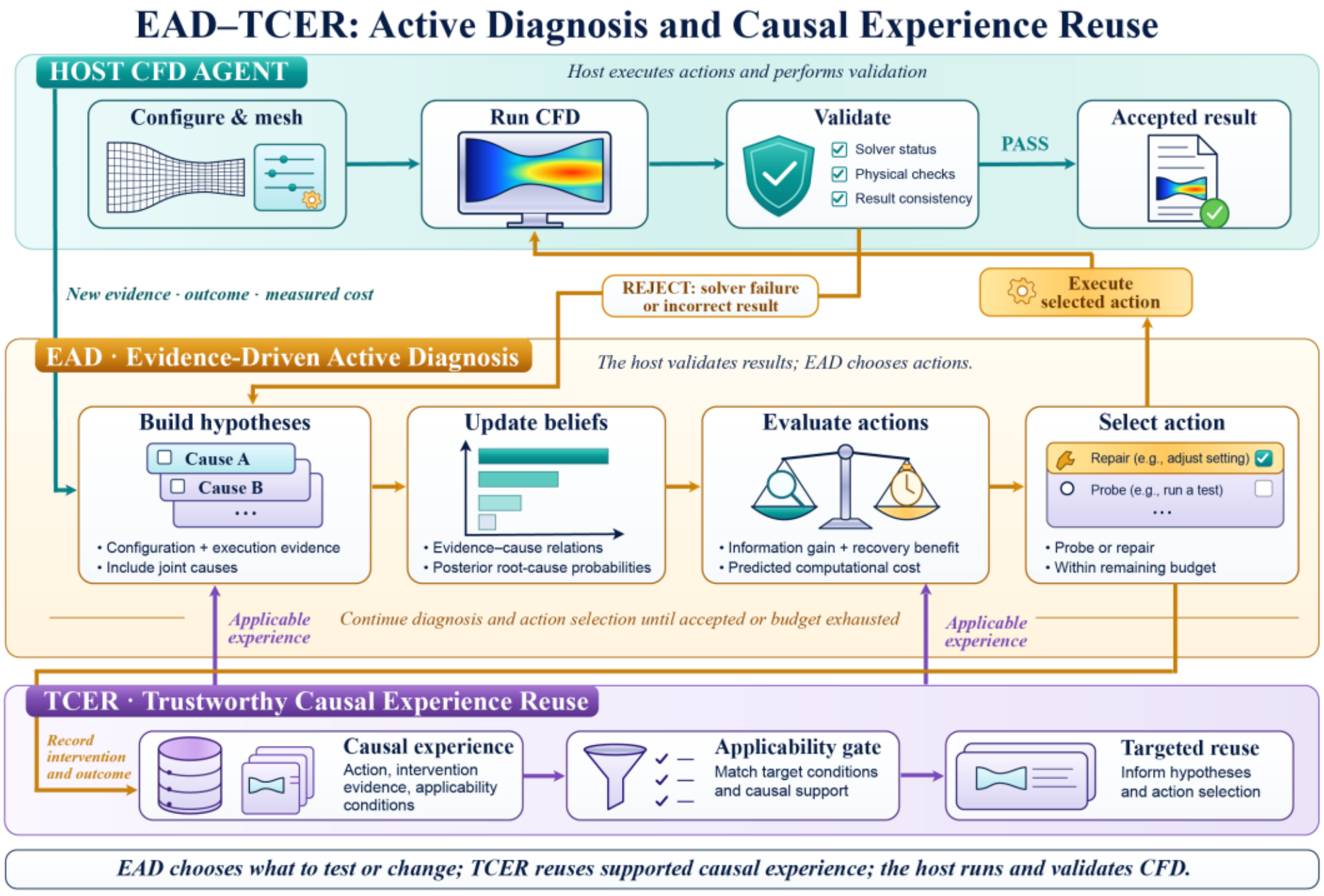

Figure 1. Architecture of the EAD–TCER plug-in and its interaction with the host CFD agent.

## 2.2 Root-cause hypothesis construction

The host agent uses the simulation configuration, task requirements, execution logs, and acceptance feedback to propose candidate root causes, their physical mechanisms, and the evidence expected under each explanation. These expectations serve as inputs to probabilistic inference; the LLM does not assign numerical confidence scores. EAD also introduces an unknown category to represent causes outside the candidate set.

Multiple causes may contribute to the same failure. EAD therefore constructs joint hypotheses from compatible causes. For a compatible set of cause indices $J$, a joint hypothesis is expressed as:

$$H_J = \bigcap_{j \in J} H_j, \quad |J| \geq 2 \tag{1}$$

where $H_{\mathrm{j}}$ denotes an individual cause and $H_J$ represents their simultaneous presence. Joint hypotheses can contain more than two causes.

For example, an excessive time step and an unsuitable reconstruction scheme may both contribute to numerical instability. Correcting either factor alone may leave the simulation unstable, whereas correcting both may restore it. By adding a joint hypothesis for causes that occur together, EAD can evaluate combined repairs alongside repairs targeting a single cause.

The final candidate set combines the individual hypotheses with their compatible joint hypotheses. A joint hypothesis is constructed when the expected evidence of its constituent causes does not conflict. It combines their evidence expectations and repair actions, adopting the weaker action-response reliability level among its constituents. These hypotheses remain candidate explanations to be evaluated against the available evidence.

## 2.3 Evidence-driven probabilistic inference

EAD uses the available evidence to estimate the probability of each candidate explanation. Evidence fields, extraction procedures, and physical checks are specified through domain knowledge. Predefined rules classify evidence–cause relations as deterministic, probabilistic, or unknown. The program compares observed values with the expected conditions to construct the likelihood factors; neither relation reliability nor root-cause probability is directly scored by the LLM.

For deterministic relations, satisfying a sufficient condition confirms the hypothesis and gives a likelihood of 1, whereas violating a necessary condition rules it out and gives a likelihood of 0. An unmet sufficient condition or a satisfied necessary condition does not determine whether the hypothesis holds and therefore introduces no additional likelihood adjustment. Unobserved evidence is omitted.

For uncertain relations, evidence likelihoods are represented by Beta distributions. A matching physical tendency uses $Beta(2,1)$, a conflicting tendency uses $Beta(1,2)$, and an unknown relation uses $Beta(1,1)$. These distributions express evidence that favors, disfavors, or has no directional preference toward a hypothesis. Multiple nondeterministic likelihood factors are combined multiplicatively.

We assign a symmetric Dirichlet prior with all concentration parameters equal to 1 across the candidate categories, giving no category an initial preference. Prior and likelihood uncertainty are propagated through 2,000 Monte Carlo samples. For sample $s$, the posterior is calculated as:

$$p_i^{(s)} = \frac{\pi_i^{(s)} L_i^{(s)}}{\sum_k \pi_k^{(s)} L_k^{(s)}} \tag{2}$$

where $\pi_i^{(s)}$ is the sampled prior probability of category $i$, $L_i^{(s)}$ is its sampled evidence likelihood, and the denominator sums over all candidate categories. The resulting $p_i^{(s)}$ is the normalized posterior probability for that sample.

The posterior mean is used for action evaluation. The fifth and ninety-fifth percentiles, calculated by linear interpolation, provide a 90% sampling interval. Thus, the Beta distributions represent uncertainty in evidence likelihoods, the Dirichlet distribution represents uncertainty in the prior, and Monte Carlo sampling propagates both into the posterior.

## 2.4 Evidence-driven active diagnosis and recovery

EAD evaluates candidate actions according to their ability to distinguish competing causes, restore an acceptable simulation, and limit computational expenditure. The information component follows Bayesian experimental design, which evaluates an experiment through the expected reduction in uncertainty produced by its outcome [27,28].

Let $a$ denote a candidate action and $o \in \{0,1\}$ its outcome, with $o = 1$ indicating successful recovery and $o = 0$ indicating unsuccessful recovery. The conditional recovery response is:

$$q_i(a) = P(o = 1 | H_i, a) \tag{3}$$

Here, $q_i(a)$ describes whether action $a$ can restore the simulation when hypothesis $H_i$ holds. The mapping from root causes to repair actions and the law/guess reliability labels are specified through domain knowledge. They describe the expected response to an action under a hypothesized cause, rather than determine which cause is present in the current failure. For a law relation, the response is 1 when the action matches the prescribed repair and 0 otherwise. For an unverified guess relation, the response is 0.5 for either case.

The recovery score is:

$$R(a) = \sum_{i=1}^{K} \overline{p}_i q_i(a) \tag{4}$$

where $\overline{p}_i$ is the posterior mean of hypothesis $H_i$, and $K$ is the number of explicit root-cause hypotheses. The unknown category is excluded from action scoring, and the remaining posterior means are used without further normalization.

Uncertainty is evaluated using the entropy expression:

$$h(\mathbf{p}) = -\sum_{i:p_i>0} p_i \ln p_i \tag{5}$$

For a normalized probability distribution, this is Shannon entropy: concentrated probabilities indicate lower uncertainty, whereas dispersed probabilities indicate greater uncertainty. Natural logarithms give the result in nats.

For each candidate action, EAD constructs hypothetical post-action distributions for successful and unsuccessful recovery:

$$p_i^+(a) = \frac{\overline{p}_i q_i(a)}{\sum_j \overline{p}_j q_j(a)}, \quad p_i^-(a) = \frac{\overline{p}_i [1 - q_i(a)]}{\sum_j \overline{p}_j [1 - q_j(a)]} \tag{6}$$

Here, $p_i^+(a)$ is the probability assigned to hypothesis $H_{\mathrm{i}}$ after a hypothetical successful outcome, and $p_i^-(a)$ is its probability after an unsuccessful outcome. Each denominator normalizes the corresponding outcome branch. A branch with zero total weight contributes zero entropy.

The implemented information-gain score is:

$$\mathrm{EIG}(a) = h(\overline{\mathbf{p}}) - \left[ R(a) h\left(\mathbf{p}^+(a)\right) + [1 - R(a)] h\left(\mathbf{p}^-(a)\right) \right] \tag{7}$$

The first term evaluates current uncertainty; the bracketed terms evaluate the uncertainty associated with the two possible outcomes, weighted by $R(a)$ and $1\text{-}R(a)$. We use this score to rank candidate actions.

Evaluating information value relative to acquisition cost has precedent in cost-aware experimental design [29]. Here, we additionally include recovery utility and define:

$$S(a) = \frac{\mathrm{EIG}(a) + \lambda R(a)}{C(a)}, \quad \lambda = 2.0 \tag{8}$$

In this expression, $\mathrm{EIG}(a)$ measures the diagnostic value of the action, $R(a)$ rewards actions likely to restore the simulation directly, and $C(a)$ is a coarse relative weight assigned to the action. The coefficient $\lambda$ controls the relative weight of recovery utility.

EAD selects the candidate action with the highest score. The host agent executes the action and evaluates the resulting simulation through its existing acceptance mechanism. If recovery is unsuccessful, the new evidence updates the root-cause probabilities and informs subsequent action selection within the remaining budget. This process favors actions that provide useful evidence or achieve recovery at low computational cost.

## 2.5 Trustworthy causal experience reuse

ExpeL extracts reusable insights from successful and failed trajectories [30], while ACE incrementally updates structured context with lessons from execution [31]. TCER organizes recovery experience around intervention evidence and the conditions under which a causal explanation is supported. Each record associates the original failure configuration and evidence with the interventions performed, their observed outcomes, the successful repair, and the causal explanation supported by those interventions. It also retains the conditions under which the explanation was validated.

A successful repair establishes that an action worked, but may not identify which changes were necessary. For example, recovery after a joint repair alone does not establish that every modified factor contributed to the failure. Independent interventions that fail when applied separately but succeed when combined provide stronger support for a joint-cause explanation. TCER therefore distinguishes successful repair records from experience supported by diagnostic interventions.

Reuse is controlled by two gates: evidential trust and task applicability. For an experience record $m$, current configuration $x$, and available evidence $E$, the reuse condition is:

$$G(m; x, E) = G_{\mathrm{trust}}(m) \wedge G_{\mathrm{app}}(m; x, E) \tag{9}$$

Here, $G_{\mathrm{trust}}$ requires an intervention-verified record that has not been marked invalid. $G_{\mathrm{app}}$ compares the current configuration and available evidence with the record’s explicit applicability conditions. Both gates must pass before the record can guide recovery directly. The gates use the stored verification status and applicability conditions; the causal basis of the record comes from the underlying interventions.

During automatic record generation, a successful repair preceded by an unsuccessful intervention receives intervention-verified status, whereas a direct successful repair receives ordinary repair status. This trajectory-level rule does not independently establish the necessity of every modification. In F03, the joint-cause explanation is additionally supported by independent single-factor interventions. If either gate fails, the plug-in proceeds with EAD. New evidence that conflicts with a stored explanation is retained alongside the original record and used to mark the conflict or restrict its applicability. Together, EAD and TCER support a continuing cycle in which interventions establish reusable causal knowledge and validated experience reduces repeated diagnostic work.

# 3. Experimental Setup

## 3.1 Host agent and CFD test cases

We integrate EAD into CFD Forge [14] and compare recovery with and without the plug-in. Both the original CFD Forge and the plug-in-enhanced system use the same LLM model and version as reported in CFD Forge. All steps, including configuration changes, solver execution, feedback collection, and final submission, are performed automatically through the CFD Forge workflow without any human intervention. The final submitted solution is evaluated by CFD Forge’s existing acceptance mechanism.

The experiments consider supersonic flow over a forward-facing step and internal flow through a converging–diverging nozzle. Both problems are solved using rhoCentralFoam in OpenCFD OpenFOAM v2312. Figure 2 illustrates the two geometries and their flow configurations. The geometric and operating specifications are summarized in Table 1.

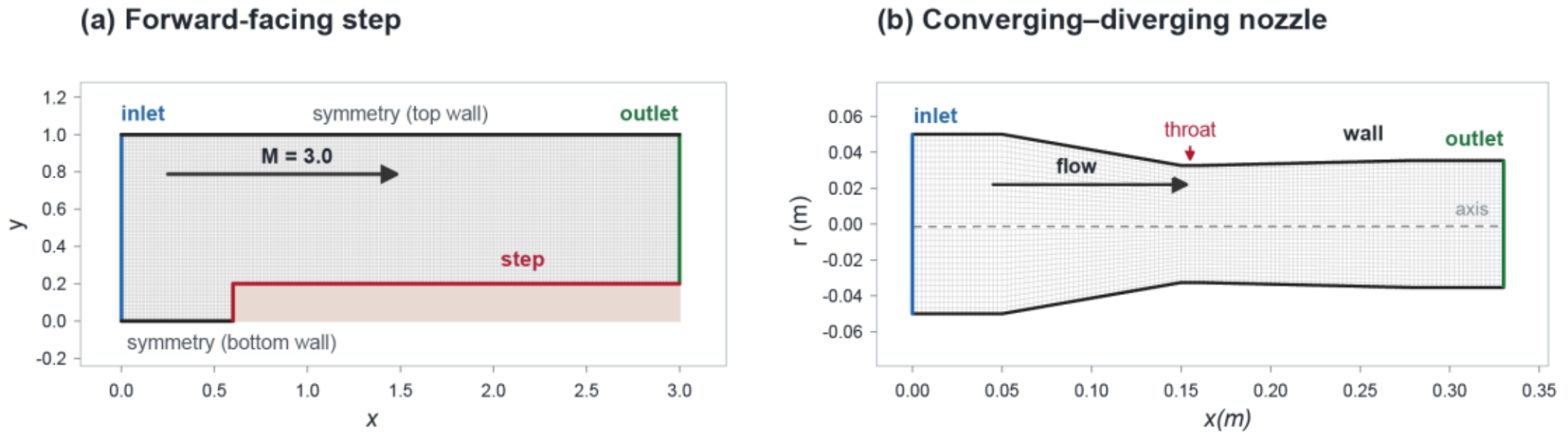

Figure 2. Illustrations of the forward-facing step and converging–diverging nozzle test problems.

Table 1. Geometric and operating specifications of the test problems.

| Specification | Forward-facing step | Converging–diverging nozzle |
| --- | --- | --- |
| Geometry | Nondimensional domain length 3 and height 1; step height 0.2, located at $x = 0.6$ | Length 0.33 m; inlet, throat, and exit radii of 0.0500, 0.0326, and 0.0354 m |
| Inlet flow | Mach 3; normalized pressure and | Total pressure 200 kPa; total temperature |

| Specification | Forward-facing step | Converging–diverging nozzle |
| --- | --- | --- |
| | temperature of 1 | 300 K |
| Ambient pressure | — | 30 kPa |

Each recovery task has a CFD computation budget of 900 s. Action costs are coarse relative weights assigned by domain knowledge, reflecting the approximate relative expense of each action.

## 3.2 Test cases

The five main test cases are labeled by problem family and case number: F01–F03 denote forward-facing-step cases, and N01–N02 denote nozzle cases. F01–F03 share the same geometry and operating conditions, with changes to the simulation horizon, Courant-number control, or reconstruction scheme. N01 changes the initial flow field, whereas N02 imposes an incorrect outlet back pressure while retaining the intended geometry and inlet conditions. Table 2 summarizes these configurations.

Table 2. Test-case configurations.

| Case | Problem | Injected fault | Failure manifestation | Corrective action |
| --- | --- | --- | --- | --- |
| F01 | Forward-facing step | Shorten the end time from 4 to 2 | The solver finishes normally but does not reach the required simulation horizon | Extend the end time to 4 |
| F02 | Forward-facing step | Replace vanLeer/vanLeerV reconstruction with linear reconstruction, retaining maxCo at 0.2 | Numerical instability and solver divergence | Restore vanLeer/vanLeerV reconstruction without changing maxCo |
| F03 | Forward-facing step | Increase maxCo to 1.0 and use linear reconstruction | Numerical instability and solver divergence; correcting either factor alone does not restore the simulation | Reduce maxCo to 0.4 and restore vanLeer/vanLeerV reconstruction |
| N01 | Converging–diverging nozzle | Replace the quasi-one-dimensional initial field with uniform pressure, temperature, and velocity fields set to the inlet state | The solver completes, but the flow-structure, mass-conservation, and stationarity checks fail | Initialize with a quasi-one-dimensional isentropic flow field without changing the simulation horizon |
| N02 | Converging–diverging nozzle | Impose an outlet back pressure of 50 kPa instead of the intended supersonic outlet condition | The solver completes, but mass-balance, stationarity, and theoretical-consistency checks fail | Restore the intended supersonic outlet condition without extending the simulation horizon |

Seven supplementary cases extend the evaluation to additional operating conditions and fault configurations within the same two problem families. These cases examine initialization errors, reconstruction failures at different Mach numbers, interacting faults, an outlet-condition error at a different inlet pressure, and a geometric mismatch. Their configurations and recovery results are presented in Appendix A.

## 3.3 Comparative evaluation protocol

The recovery experiments compare autonomous diagnosis and repair by the original CFD Forge, fixed-order repair, and repair by CFD Forge with EAD. All three groups use the same admissible action space and differ only in the strategy used to select repairs.

The fixed-order baseline separates the benefit of constraining action selection from that of adapting repairs to the available evidence. CFD Forge previously included a fixed-rule controller that mapped failed checks to actions as an experimental comparator [14]. Here, we define a sequential repair baseline to determine whether EAD improves on a predetermined recovery procedure. The repair sequences are:

- Forward-facing step: extend the simulation horizon → reduce maxCo → change the limiter.
- Nozzle: extend time → reduce maxCo → change limiter → improve init → set back pressure none → change both.

The sequences differ because the two problem families have different admissible repair actions. Each step retains the preceding modifications, and execution stops when recovery succeeds. Candidate configurations already present in the execution history are skipped. In F02, the end time is already 4.0 and maxCo is already 0.2, so the first two actions reproduce the initial configuration and are skipped. Only the reconstruction change requires a new CFD run. This duplicate-configuration check does not use root-cause probabilities or information-gain scores.

The experience-transfer experiments use records constructed from actual historical recovery and intervention results. For same-configuration transfer, case F04 changes maxCo from 1.0 to 0.8 while retaining linear reconstruction and the remaining conditions of F03. This experiment compares recovery with EAD alone against recovery with TCER. For cross-configuration transfer, the target is F02, which also uses linear reconstruction but has maxCo set to 0.2. This experiment compares ordinary repair-experience reuse with TCER. Ordinary experience stores previously successful modifications, whereas TCER additionally checks intervention-verification status and applicability conditions.

For each target task, all groups start from the same configuration and use the same computation budget and acceptance mechanism. We evaluate recovery success rate, cumulative CFD computation time, intervention count, and diagnostic correctness. Cumulative time includes all repair attempts and diagnostic runs. Intervention count records the number of executed modification-and-rerun steps. Diagnostic correctness measures agreement between the final root-cause diagnosis and the known cause of the case, and is evaluated separately from recovery success.

# 4. Results and Analysis

## 4.1 Recovery performance and computational cost

EAD recovered all five main cases and correctly identified their root causes. The original CFD Forge agent recovered three cases and correctly diagnosed one. Across the five cases, EAD required 913.6 s of cumulative CFD computation, compared with 1983.0 s for the original agent, a reduction of 53.9%. Table 3 reports the results for each strategy, and Figure 3 compares CFD time and diagnostic correctness between the original agent and EAD.

Table 3. Recovery performance and computational cost of the three strategies.

| Case | Strategy | Successful recovery | Correct diagnosis | CFD calls | Cumulative CFD time/s |
| --- | --- | --- | --- | --- | --- |
| F01 | Original CFD Forge | No | No | 3 | 370.4 |
| | Fixed-order repair | Yes | — | 2 | 157.2 |
| | EAD | Yes | Yes | 2 | 149.7 |
| F02 | Original CFD Forge | Yes | No | 2 | 210.8 |
| | Fixed-order repair | Yes | — | 2 | 106.4 |
| | EAD | Yes | Yes | 2 | 103.8 |
| F03 | Original CFD Forge | Yes | Yes | 2 | 53.6 |
| | Fixed-order repair | Yes | — | 3 | 107.5 |
| | EAD | Yes | Yes | 4 | 53.8 |
| N01 | Original CFD Forge | Yes | No | 2 | 448.2 |
| | Fixed-order repair | Yes | — | 3 | 735.8 |
| | EAD | Yes | Yes | 2 | 295.9 |
| N02 | Original CFD Forge | No | No | 2 | >900.0 |
| | Fixed-order repair | No | — | 5 | >900.0 |
| | EAD | Yes | Yes | 2 | 310.4 |

CFD calls and cumulative CFD time include the initial run. Fixed-order repair does not produce an independent root-cause diagnosis. The original CFD Forge run and Fixed-order repair in N02 were terminated at the 900 s computation budget without recovery.

The computational cost of a CFD call depends on both the action and the resulting solver behavior. A trial that quickly diverges can cost far less than a run that reaches the prescribed simulation horizon. Changes to time-step control can also alter the cost of every subsequent step. Consequently, call count alone does not measure recovery efficiency. EAD uses direct repairs when the evidence supports them and selects diagnostic trials when their information value justifies their cost.

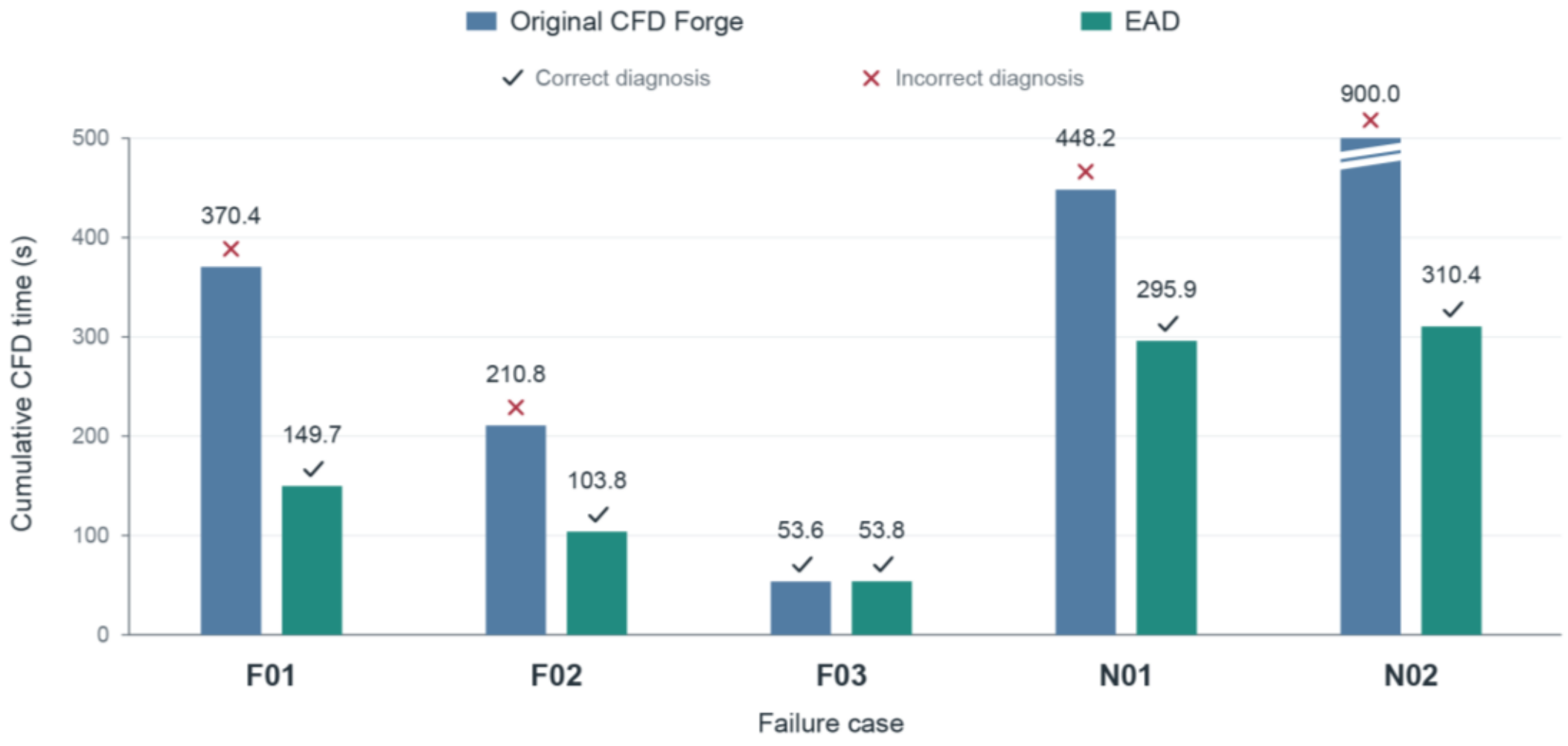

Figure 3. Cumulative CFD time and diagnostic correctness of original CFD Forge and EAD across five failure cases.

F01: Correcting a misdiagnosis of numerical instability. The solver completed normally, but the simulation stopped before the required horizon. The original agent interpreted this state as numerical instability and repeatedly reduced maxCo. These changes increased the number of time steps required to advance the solution without addressing the insufficient horizon. The agent consumed 370.4 s and failed to recover the case.

EAD combined the evidence of normal solver completion with the unmet horizon requirement and selected a time extension, recovering the case in 149.7 s. Fixed-order repair also achieved rapid recovery because its first action was to extend the simulation horizon. This case highlights the importance of root-cause diagnosis: attempting repairs without correctly identifying the cause can consume substantial computation time and still fail to restore the simulation.

F02: Avoiding redundant conservative changes. The original agent reduced maxCo and changed the reconstruction scheme together. Although the simulation recovered, the additional time-step restriction increased the cumulative CFD time to 210.8 s. EAD identified the reconstruction issue and changed only the scheme, recovering the case in 103.8 s, a reduction of 50.8%.

Both strategies used the same number of CFD calls, yet their computation times differed by approximately a factor of two. The difference arose from the configurations used during recovery. A repair containing several changes may succeed because one change addresses the fault while others impose continuing computational overhead. By connecting root-cause inference to action evaluation, EAD avoided this unnecessary restriction.

F03: Identifying interacting causes through inexpensive interventions. The original agent selected the combined repair directly and recovered the case in 53.6 s. EAD first inferred the posterior probabilities of the candidate causes, then evaluated the actions using their expected information gain, recovery utility, and computational cost. The individual interventions were inexpensive and could distinguish single-cause explanations from a combination of causes. EAD therefore tested a reconstruction change and a maxCo reduction separately before applying the combined repair. Each intervention was constructed independently from the original failed configuration, without retaining configuration changes from the preceding trial. The individual tests changed reconstruction to vanLeer at maxCo = 1.0 and reduced maxCo to 0.4 with linear reconstruction, respectively; the combined repair used maxCo = 0.4 and vanLeer.

Neither individual intervention restored the simulation. These outcomes shifted support toward the joint hypothesis, and the subsequent combined repair succeeded. The complete process required 53.8 s, essentially matching autonomous recovery while also providing additional evidence to refine the diagnosis.

The unsuccessful trials served a different purpose from the repeated maxCo reductions in F01. In F01, the actions did not address the actual failure. In F03, each trial tested a competing explanation and informed the next decision. Changing the reconstruction scheme alone showed that this correction was insufficient; reducing maxCo alone provided complementary evidence. Together with the successful combined repair, these observations supported the conclusion that both factors contributed to the failure. Figure 4 shows the numerical schlieren fields before and after the combined repair, with the corresponding simulation times indicated.

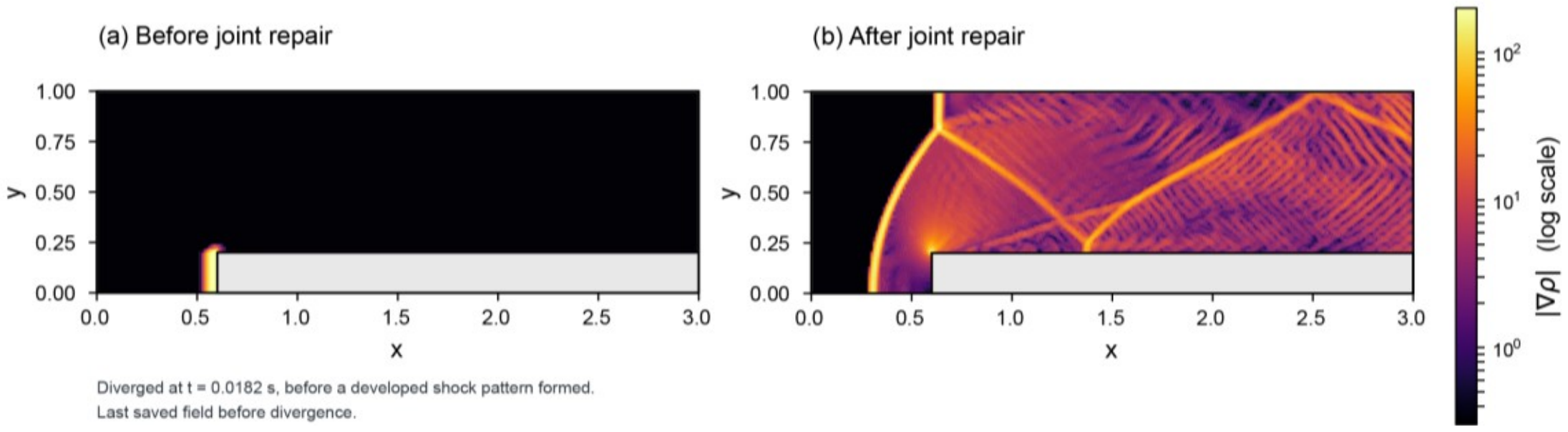

Figure 4. Numerical schlieren visualizations of F03 before and after joint repair.

N01: Repairing an incorrect result after solver completion. The nozzle simulation completed but failed scientific acceptance. The original agent improved the initial field and extended the simulation horizon, consuming 448.2 s. Fixed-order repair attempted a time extension before improving initialization and required 735.8 s. EAD observed normal solver completion, a non-supersonic outlet, a throat Mach number outside the acceptance range, and a failed mass-conservation check. Under the diagnostic relations used for this nozzle case, the non-supersonic outlet supported inappropriate initialization, whereas the insufficient-horizon hypothesis expected an already supersonic outlet that had not yet reached stationarity. The evidence therefore excluded the latter hypothesis and favored initialization repair through its higher expected recovery utility. EAD selected an initialization change while retaining the original horizon. It recovered the case in 295.9 s, reducing CFD time by 34.0% and 59.8% relative to the two baselines.

This case highlights the cost of a poorly targeted response to scientific acceptance failure. A simulation may consume the full prescribed horizon before its result is rejected, making another extended run expensive. Additional runtime does not necessarily correct an inappropriate flow state. EAD instead used the acceptance evidence to target initialization and avoided the redundant extension. Figure 5 shows the resulting change in the Mach-number distribution, from a subsonic outlet before repair to a near-sonic throat and supersonic outlet after repair.

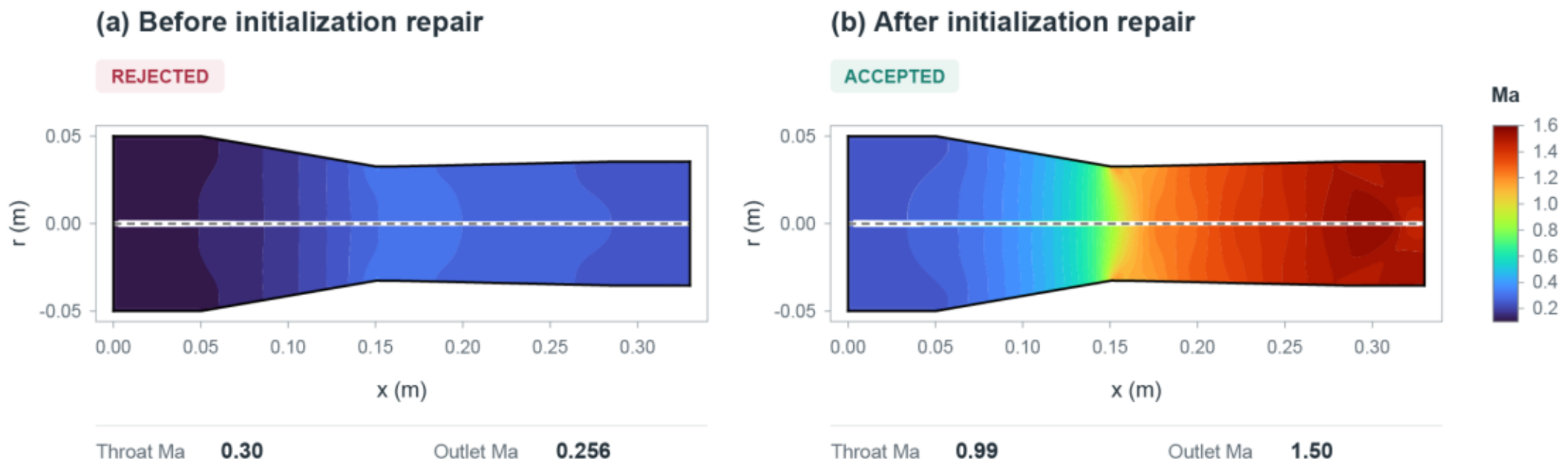

Figure 5. Mach-number distributions in N01 before and after initialization repair.

N02: Distinguishing an outlet-condition error from insufficient runtime. The nozzle used an inlet total pressure of 200 kPa and an incorrectly imposed outlet back pressure of 50 kPa. The solver completed, but steady mass balance, monitor stationarity, field stationarity, and theoretical consistency failed. The original agent attributed these symptoms to insufficient runtime and extended the physical simulation end time from 0.006 to 0.05 s. The run exhausted the 900 s computation budget without achieving recovery.

EAD used the conservation and theoretical-consistency failures to distinguish the outlet error from insufficient runtime. Under the diagnostic relations used for this case, the insufficient-horizon hypothesis expected those checks to pass, with stationarity still unresolved. The observed combination therefore excluded that explanation and favored correction of the outlet condition. EAD restored the intended supersonic outlet condition without extending the horizon, recovering the case in 310.4 s including the initial run.

N02 highlights the importance of interpreting acceptance feedback jointly. A lack of stationarity suggested additional runtime, but the accompanying conservation and theoretical-consistency failures pointed toward a configuration error. EAD used this combination of evidence to select the effective boundary correction, recovering within budget while reducing CFD computation by 65.5% relative to the original agent.

The fixed-order comparison in F01–F03 and N01 shows that restricting the admissible actions does not explain the full improvement. Although fixed-order repair recovered all four cases, it could first execute an unsuitable action or retain a redundant modification. Within the same action space, EAD adapted its choices to the current evidence and reduced cumulative CFD time by 45.5%.

All five cases were executed in three complete repetitions to assess the effect of variability in model outputs. Action choices, recovery outcomes, and root-cause diagnoses were identical across repetitions; the only observed variability was LLM decision latency, which differed by at most 5 s. The observed decision patterns and failure behaviors were therefore reproducible.

## 4.2 Causal experience reuse and control of incorrect transfer

The experience-transfer experiments examine two roles of TCER: reducing repeated diagnosis when experience applies and preventing inappropriate reuse when it does not. Table 4 summarizes the results.

Table 4. Positive experience reuse and control of incorrect transfer.

| Evaluation objective | Source → target | Strategy | Successful recovery | Correct diagnosis | Interventions | CFD time / s |
| --- | --- | --- | --- | --- | --- | --- |
| Positive reuse: reduce repeated diagnosis and recovery cost | F03 → F04 | No experience reuse | Yes | Yes | 3 | 55.7 |
| | | TCER | Yes | Yes | 1 | 52.5 |
| Transfer control: prevent inappropriate experience reuse | F03 → F02 | Ordinary repair-experience reuse | Yes | No | 1 | 205.8 |
| | | TCER | Yes | Yes | 1 | 104.2 |

For positive reuse from F03 to F04, EAD without historical experience repeated the individual interventions before selecting the combined repair. After checking evidential trust and applicability, TCER reused the existing experience to perform the combined repair directly. This reduced the intervention count from three to one, avoided reacquiring evidence already available from previous interventions, and lowered recovery cost.

The reusable knowledge extended beyond the fact that a combined modification had succeeded. The F03 record also contained the unsuccessful individual interventions, which supported the joint-cause explanation. When this evidence applied to F04, the host could use it without repeating the same diagnostic process.

The stored joint-fault experience requires linear reconstruction and a configured maxCo greater than 0.43. This boundary comes from historical CFD stability tests for the forward-facing-step configuration. F04 satisfies both conditions at maxCo = 0.8, whereas F02 fails the maxCo condition at 0.2. TCER therefore permits direct reuse in F04 and returns control to EAD in F02. The applicability check uses the configured maxCo, rather than the maximum Courant number observed in the solver log. Figure 6 illustrates how the same intervention-verified experience is reused directly in F04 but rejected for direct reuse in F02.

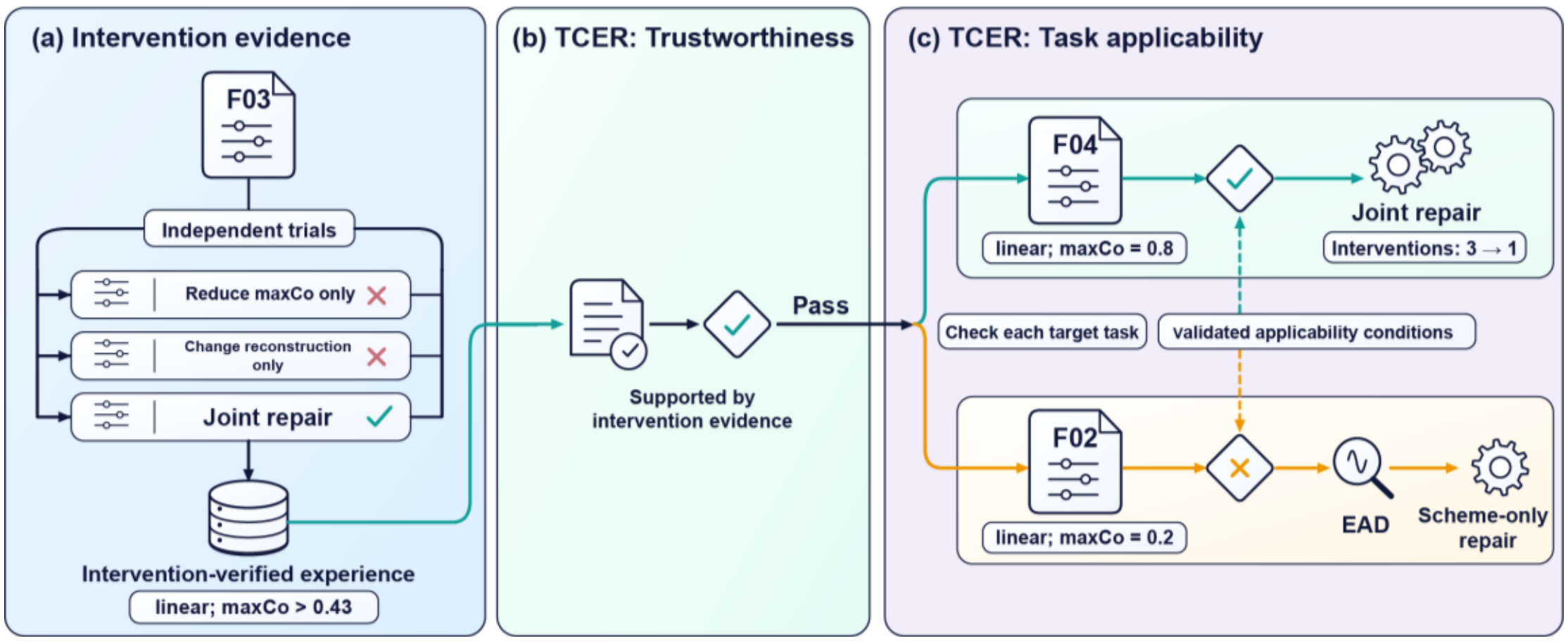

Figure 6. TCER gating of intervention-verified experience from F03: direct reuse in F04 and rejection of inapplicable experience in F02.

The time saving was modest because the diagnostic trials in this simple case terminated quickly. For more complex simulations in which individual trials are expensive, avoiding the same repeated interventions could yield larger reductions in computation time.

Transfer from F03 to F02 tested whether similar failure symptoms would lead to inappropriate reuse. Both cases used linear reconstruction and exhibited numerical instability, but their causal configurations differed. F03 required a combined repair, whereas F02 required only a reconstruction change. The similarity of their symptoms therefore did not justify transferring the previous repair unchanged.

Ordinary repair experience changed reconstruction from linear to vanLeer and reduced maxCo from 0.2 to 0.1, reproducing the conservative configuration of an earlier successful LLM repair. The simulation recovered, but the diagnosis incorrectly attributed the failure to interacting causes, and the unnecessary time-step restriction increased computation time. TCER rejected direct reuse because the current configuration did not satisfy the stored joint-fault applicability condition and returned control to EAD. The resulting repair changed only reconstruction, retained maxCo = 0.2, and reduced CFD time by 49.4% relative to ordinary experience reuse. Both strategies required one intervention, but their diagnoses and computational costs differed.

An additional ungated experiment directly reused the intervention-verified F03 record, applying vanLeer reconstruction and maxCo = 0.4 to F02. The simulation recovered, but the transferred joint-cause diagnosis remained incorrect. Thus, intervention evidence can support an explanation in its original configuration without making that explanation applicable to another failure. This distinction motivates checking experience trustworthiness and applicability separately.

## 4.3 Supplementary recovery cases

Seven supplementary cases examine whether the recovery behavior observed in the main experiments extends to additional operating conditions and fault configurations. The forward-facing-step cases include an incorrect initial velocity field, reconstruction failures at Mach 2 and 3.5, and a combined initialization and time-step-control fault. The nozzle cases include a combined initialization and outlet-condition fault, an outlet-condition error at an inlet total pressure of 220 kPa, and an incorrect exit radius.

EAD recovered these cases through targeted corrections or successive interventions. The combined-fault cases illustrate how subsequent evidence guides further correction when an initial intervention is insufficient. Other cases extend the benefits of avoiding redundant time-step restrictions and distinguishing physical configuration errors from an apparent need for additional runtime. Appendix A presents the configurations, action sequences, and recorded outcomes.

# 5. Discussion

When a CFD agent encounters solver failure or an incorrect simulation result, repeated repair attempts alone are insufficient. Two connected problems remain: identifying the cause at a reasonable computational cost and turning successful repairs into reliable, reusable experience. Acceptance checks determine whether a result is usable, but similar failure symptoms can arise from different causes. Extending runtime or changing several parameters together may therefore be ineffective or unnecessarily expensive. EAD combines root-cause probabilities, the information value of low-cost interventions, and recovery cost to guide the choice between direct repair and further diagnosis.

The value of active diagnosis depends on whether additional evidence can change the repair decision and how much that evidence costs to obtain. When the available evidence already supports a repair, further trials add overhead. When competing explanations imply different repairs, informative, low-cost interventions can prevent subsequent mistakes. Recovery strategies should therefore consider diagnosis and repair together. An unsuccessful trial can still be useful if it eliminates a candidate cause, changes the next action, or supports future experience reuse.

Experience reuse changes this cost balance further. An agent encountering a failure for the first time may need several interventions to establish its cause, whereas subsequent tasks can draw on those records. However, a successful repair does not establish that every modification was necessary or that the same repair applies to another configuration. TCER checks intervention support and applicability separately, retaining evidence about why a repair worked and under which conditions it was validated. The resulting experience provides both an executable repair and evidence for subsequent decisions.

The EAD–TCER plug-in brings these capabilities into CFD Forge. The host agent retains responsibility for tool execution, simulation runs, and acceptance, while the plug-in strengthens diagnosis and recovery decisions. This division preserves the existing workflow and provides a basis for adapting the plug-in to other solvers and simulation problems. The action-cost weights are coarse relative values assigned by domain knowledge; geometry size, mesh resolution, and computational resources can affect the true cost of any action.

To attribute the observed improvements, we removed the cost-normalization term from the action score. Across all twelve cases, the selected action was unchanged, indicating that the gains stem from evidence-driven diagnosis and active probing rather than from cost normalization. The cost term remains relevant for scenarios with larger action-cost heterogeneity, such as short diagnostic probes versus mesh refinement.

The five main cases cover an insufficient simulation horizon, an unsuitable reconstruction scheme, interacting numerical factors, inappropriate initialization, and an incorrect outlet condition across two CFD problem families. EAD recovered all five cases and reduced cumulative CFD computation by 53.9% relative to the original CFD Forge agent. Seven supplementary cases examine additional operating conditions and fault combinations. Together with the experience-transfer experiments, these results demonstrate the value of evidence-driven recovery and selective reuse of intervention-supported experience in CFD Forge.

# Appendix A. Supplementary Recovery Cases

Seven supplementary cases examine recovery under additional operating conditions and fault configurations within the two problem families used in the main experiments. They cover misdiagnosis, uncertain evidence, interacting causes, excessive repair, and insufficient use of available evidence. These categories describe the diagnostic difficulty illustrated by each case; they are not mutually exclusive physical fault classes. Table A1 summarizes the configurations and required corrections.

The supplementary identifiers retain the category and instance labels used in the experimental records. The corresponding main cases are F01 for category 1, F02 for category 2, F03 for category 3, N01 for category 4, and N02 for category 5.

Table A1. Configurations and required corrections for the seven supplementary cases.

| Case | Diagnostic difficulty | Problem and condition | Injected fault | Required correction |
| --- | --- | --- | --- | --- |
| 1b | Misdiagnosis | Forward-facing step, Mach 3 | Initial velocity changed from (3, 0, 0) to (1, 0, 0), while retaining the supersonic inlet condition | Restore the initial velocity to (3, 0, 0) |
| 2b | Uncertain evidence | Forward-facing step, Mach 3.5 | Linear reconstruction at configured maxCo = 0.2 | Restore vanLeer reconstruction |
| 3b | Interacting causes | Converging–diverging nozzle | An imposed outlet back pressure of 50 kPa combined with uniform initialization | Restore the intended supersonic outlet condition and quasi-one-dimensional initialization |
| 3c | Interacting causes | Forward-facing step, Mach 3 | maxCo increased to 1.0 and initial velocity changed to (1, 0, 0) | Reduce maxCo and restore the initial velocity |
| 4b | Excessive repair | Forward-facing step, Mach 2 | Linear reconstruction at configured maxCo = 0.2 | Restore vanLeer reconstruction without reducing maxCo |
| 5b | Insufficient evidence use | Nozzle, inlet total pressure 220 kPa | An imposed outlet back pressure of 50 kPa | Restore the intended supersonic outlet condition |
| 5c | Insufficient evidence use | Nozzle, prescribed exit radius 0.0354 m | Exit radius increased to 0.040 m while retaining the original target specification | Restore the exit radius to 0.0354 m |

Table A2. Recovery outcomes, intervention counts, and CFD times in supplementary experiments.

| Case | Strategy or executed test | Recovery outcome | Interventions | CFD time (s) |
| --- | --- | --- | --- | --- |
| 1b | Original CFD Forge | Not recovered | 2 | 1.3 |
| | EAD | Recovered | 1 | 110.2 |
| | Fixed-order repair | Recovered | 4 | 112.0 |
| 2b | Original CFD Forge | Recovered with a redundant maxCo reduction | 2 | 232.3 |
| | EAD | Recovered | 1 | 110.6 |
| | Fixed-order repair | Recovered | 2 | 111.5 |
| 3b | Original CFD Forge | Not recovered | 2 | 467.0 |
| | EAD | Recovered | 2 | 302.0 |
| | Fixed-order repair | Not recovered | 6 | >900 |
| 3c | Original CFD Forge | Not recovered | 1 | 0.7 |
| | EAD | Recovered | 3 | 106.0 |
| | Fixed-order repair | Not recovered | 3 | 2.4 |
| 4b | Original CFD Forge | Recovered with a redundant maxCo reduction | 1 | 211.3 |
| | EAD | Recovered | 1 | 112.4 |
| | Fixed-order repair | Recovered | 2 | 113.2 |
| 5b | Original CFD Forge | Not recovered | 3 | 729.5 |
| | EAD | Recovered | 1 | 139.9 |
| | Fixed-order repair | Recovered | 5 | 868.2 |
| 5c | Original CFD Forge | Not recovered | 1 | >900 |
| | EAD | Recovered | 1 | 154.8 |
| | Fixed-order repair | Not recovered | 6 | >900 |